\pdfoutput=1
\documentclass[11pt]{article}

\usepackage{amsmath,amssymb,amsthm}
\usepackage[margin=1in]{geometry}
\usepackage{graphicx}
\usepackage{hyperref}

\numberwithin{equation}{section}

\newtheorem{Theorem}{Theorem}[section]
\newtheorem*{Theorem*}{Theorem}

\theoremstyle{definition}

\newtheorem{assumption}[Theorem]{Assumption}

\title{Linear reductions of Laplace sequences and Lax pairs\\ for semi-discrete equations}

\author{Maria Kuznetsova\\
Institute of Mathematics, Ufa Federal Research Centre, Russian Academy of Sciences\\
\texttt{mnikuznetsova@gmail.com}}

\date{}

\begin{document}

\maketitle

\begin{abstract}
We consider semi-discrete hyperbolic equations $u_{n+1,x}=f(u_{n,x},u_{n+1},u_n)$ and the method proposed in papers \cite{HKP16, FK24, HFK24, Kh26} for constructing their Lax pairs from a reduction of the Laplace sequence of the linearized equation. In this approach the coefficients of the reduction satisfy a nonlinear system of differential--difference equations, and finding them is the main obstruction. We improve the method and show that if a few generalized symmetries of the equation are known, these coefficients can be found from linear algebraic equations.  We apply the method to equations (S1) and (S14) of classification \cite{Gar23}. For both equations we constructed Lax pairs and recursion operators in both the $x$- and the $n$-directions. 
\end{abstract}


%=====================================================================
\section{Introduction}\label{sec:intro}
%=====================================================================

We consider the problem of constructing Lax pairs
for semi-discrete hyperbolic equations of the form
\[
u_{n+1,x}=f(u_{n,x},u_{n+1},u_n),
\]
where $u=u_n(x)$ depends on an integer $n$ and a
continuous variable $x$. 

Constructive approaches to Lax representations
exploit different structures \cite{WE75, Mik81, HHLG12, BHQK13}.
The symmetry approach provides integrability
conditions and classification results for
nonlinear equations~\cite{MSY87,ASY00,Yam06,MWX11,LWY22}.
Its  perturbative version, developed by Mikhailov
and Novikov~\cite{MN02}, was extended to evolutionary
differential--difference equations by Mikhailov,
Novikov and Wang~\cite{MNW22}. An extensive list
of integrable differential--difference equations,
together with their symmetries, recursion operators
and Lax representations, is given in~\cite{KMW13}.
Habibullin and Khakimova used invariant manifolds
of linearized equations to construct Lax pairs
and recursion operators~\cite{HK17,HK18}.

For continuous scalar hyperbolic equations,
Darboux integrability is characterized by
termination of the Laplace sequence of the
linearized equation in both directions through
the vanishing of Laplace invariants~\cite{SZ95}.
The sine-Gordon equation exhibits a different
mechanism. Its sequence of Laplace invariants is nonterminating,
but it admits a finite reduction~\cite{HKP16}. The
coefficients of the linear relation between Laplace invariants depend on the dynamical variables
and a spectral parameter $\lambda$. When the
relations are compatible with the Laplace
transformations, the resulting finite-dimensional
auxiliary system gives a Lax pair.

The approach to constructing Lax pairs by
reducing the Laplace sequence was proposed
in~\cite{HKP16}. In~\cite{HFK24}, finite reduction
was conjectured for integrable continuous
hyperbolic equations of the soliton type. The results of~\cite{HKP16,HFK24,FK24}
establish finite reductions for the continuous
equations of sine-Gordon type listed
in~\cite{FK24}.

In the semi-discrete setting, equations of
Liouville type were studied in~\cite{AS99,HP07,HZS11}.
For equations of soliton type, integrability
conditions were derived in~\cite{GH21}, and
classifications based on third- and fifth-order
symmetries in the $x$-direction were obtained
in~\cite{Gar23} and~\cite{Gar25}, respectively.
Semi-discrete hyperbolic systems with a nonstandard
structure of generalized symmetries were obtained
in~\cite{GMY14}. In the paper~\cite{Kh26}
a finite Laplace reduction for the equation
\[
y_{n+1,x}=-y_{n,x}-(y_{n+1}-y_n)^2,
\]
was constructed.

In the Laplace-sequence approach, determining the
coefficients of the reduction is the main
computational step. The compatibility conditions
in the semi-discrete case form a nonlinear system
of differential--difference equations for the
unknown coefficient functions. We refine this
step by using known generalized symmetries to
obtain linear algebraic equations for these
functions under a prescribed reduction ansatz.
We apply the procedure to equations (S1) and (S14) from the classification~\cite{Gar23}.
For both equations we constructed $3\times3$ Lax pairs,
$2\times2$ Lax pairs related to them through quadratic combinations
of solutions, and recursion operators in both the $x$- and the
$n$-directions. To our knowledge, the recursion operators in the $n$-direction were not previously known.

The paper is organized as follows.
Section~\ref{sec:prelim} recalls the construction
of a finite reduction of the Laplace sequence
and the corresponding $3\times3$ Lax pair.
Section~\ref{sec:method} describes the procedure
for computing the reduction coefficients.
Sections~\ref{sec:S1} and~\ref{sec:S14} treat
equations (S1) and (S14), respectively.
Section~\ref{sec:discussion} contains concluding
remarks. Auxiliary expressions used in the
computations are collected in the appendix.

%=====================================================================
\section{Preliminaries}\label{sec:prelim}
%=====================================================================

Consider an equation of the form
\begin{equation}\label{eq:main}
u_{n+1,x}=f(u_{n,x},u_{n+1},u_n),
\end{equation}
where $u_n=u_n(x)$ depends on a continuous variable $x$
and an integer $n$.
We denote the total derivative with respect to $x$ by
$D_x$ and the shift operator by $D_n$, so that
$D_nh_n=h_{n+1}$.
Derivatives are also denoted by subscripts:
$u_{n,x}=D_xu_n$, $v_{n,xx}=D_x^2v_n$, etc.
When only one value of $n$ is involved, we sometimes
omit the index and write $u=u_n$, $u_x=u_{n,x}$,
$v=v_n$, $v_x=v_{n,x}$.

Using~\eqref{eq:main} and its shifts, we express the
derivatives $u_{n+k,x}$, $k\ne0$, in terms of the
dynamical variables
\begin{equation}\label{eq:dynvars}
\dots,u_{n-1},\ u_n,\ u_{n+1},\dots
\qquad\mbox{and}\qquad
u_{n,x},\ u_{n,xx},\ u_{n,xxx},\dots .
\end{equation}
These quantities are treated as independent variables.
All local functions considered below depend on finitely
many of them.

The linearization of~\eqref{eq:main} is
\begin{equation}\label{eq:lin}
\begin{gathered}
v_{n+1,x}+a_nv_{n,x}+b_nv_{n+1}+c_nv_n=0,\\
a_n=-\frac{\partial f}{\partial u_{n,x}},\qquad
b_n=-\frac{\partial f}{\partial u_{n+1}},\qquad
c_n=-\frac{\partial f}{\partial u_n}.
\end{gathered}
\end{equation}

A local function $\sigma$ is the characteristic of a
generalized symmetry of~\eqref{eq:main} if $v_n=\sigma$
satisfies~\eqref{eq:lin} on every solution
of~\eqref{eq:main}.
In other words, after substituting $v_n=\sigma$ and
eliminating all derivatives $u_{n+k,x}$, $k\ne0$, by
means of~\eqref{eq:main}, the linearized equation becomes
an identity in the variables~\eqref{eq:dynvars}
\cite{GH21,Gar23}.
For brevity, we refer to the characteristic $\sigma$
itself as a symmetry.

We distinguish between two types of symmetries:
\emph{$x$-symmetries}, which depend on $u_n$ and finitely
many of its $x$-derivatives, and \emph{$n$-symmetries},
which depend on finitely many shifts of $u_n$.
In the examples below, the $n$-symmetries used as input
for the construction depend only on $u_{n-1}$, $u_n$
and $u_{n+1}$.
The higher symmetries used as input are taken from the
classification~\cite{Gar23}.

We also use two classical symmetries.
Every equation of the form~\eqref{eq:main} is invariant
under translations $x\mapsto x+\varepsilon$, which gives
the symmetry $\sigma=u_{n,x}$.
If $f$ depends on $u_{n+1}$ and $u_n$ only through the
difference $u_{n+1}-u_n$, then~\eqref{eq:main} is also
invariant under $u_n\mapsto u_n+\varepsilon$, which gives
the symmetry $\sigma=1$.

The Laplace invariants of~\eqref{eq:lin} are
\cite{AS99,Kh26}
\begin{equation}\label{eq:factor}
H_{n,[0]}=c_n-a_nb_{n-1},\qquad
K_{n,[0]}=c_n-a_nb_n-D_x(a_n).
\end{equation}
We also introduce the coefficients
\[
b_{n-1,[1]}=b_{n-2}-D_x\ln H_{n-1,[0]},\qquad
a_{n,[-1]}=a_n\frac{K_{n+1,[0]}}{K_{n,[0]}} .
\]

For any function $v=v_n$, define four new functions by
\begin{equation}\label{eq:chain}
\begin{aligned}
&v_{[1]}=v_x+b_{n-1}v,
&\qquad&
v_{[2]}=D_x(v_{[1]})+b_{n-1,[1]}\,v_{[1]},\\
&v_{[-1]}=D_nv+a_nv,
&&
v_{[-2]}=D_nv_{[-1]}+a_{n,[-1]}\,v_{[-1]}.
\end{aligned}
\end{equation}
These are the first steps of the sequence of Laplace
transformations of~\eqref{eq:lin}.
If $v$ is a solution of~\eqref{eq:lin}, then
\begin{equation}\label{eq:onsol}
D_n v_{[1]}=-a_nv_{[1]}-H_{n,[0]}v,\qquad
D_x(v_{[-1]})=-b_nv_{[-1]}-K_{n,[0]}v .
\end{equation}
Throughout the paper we consider the nondegenerate case
$H_{n,[0]}\ne0$ and $K_{n,[0]}\ne0$.

Following~\cite{HKP16,Kh26}, we consider a
three-component reduction of the Laplace sequence
given by the linear relations
\begin{equation}\label{eq:closure}
\begin{aligned}
&v_{[2]}=\alpha_{[-1]}v_{[-1]}
+\alpha_{[0]}v+\alpha_{[1]}v_{[1]},\\
&v_{[-2]}=\beta_{[-1]}v_{[-1]}
+\beta_{[0]}v+\beta_{[1]}v_{[1]},
\end{aligned}
\end{equation}
whose coefficients depend on the dynamical
variables~\eqref{eq:dynvars} and on a spectral parameter
$\lambda$.

Put $\Psi=(v_{[1]},v,v_{[-1]})^{\mathsf T}$.
By~\eqref{eq:chain}, \eqref{eq:onsol}
and~\eqref{eq:closure}, the vector $\Psi$ satisfies
the linear system
\begin{equation}\label{eq:pair3}
\Psi_x=A\Psi,\qquad D_n\Psi=B\Psi,
\end{equation}
where
\begin{equation}\label{eq:AB}
\begin{gathered}
A=\left(\begin{array}{ccc}
\alpha_{[1]}-b_{n-1,[1]}&\alpha_{[0]}&\alpha_{[-1]}\\
1&-b_{n-1}&0\\
0&-K_{n,[0]}&-b_n
\end{array}\right),\\[4pt]
B=\left(\begin{array}{ccc}
-a_n&-H_{n,[0]}&0\\
0&-a_n&1\\
\beta_{[1]}&\beta_{[0]}&\beta_{[-1]}-a_{n,[-1]}
\end{array}\right).
\end{gathered}
\end{equation}

The compatibility condition for~\eqref{eq:pair3} is
\begin{equation}\label{eq:compat}
D_xB+BA-(D_nA)B=0 .
\end{equation}
If~\eqref{eq:compat} holds identically in $\lambda$
on solutions of~\eqref{eq:main}, then~\eqref{eq:pair3}
is a $3\times3$ Lax pair
for~\eqref{eq:main}~\cite{HKP16,Kh26}.

Every solution $\Psi=(\Psi_1,v,\Psi_3)^{\mathsf T}$
of~\eqref{eq:pair3} is determined by its middle component
$v$.
Indeed, the second rows of $A$ and $B$ give
$\Psi_1=v_{[1]}$ and $\Psi_3=v_{[-1]}$, respectively,
while the third row of $A$ is equivalent
to~\eqref{eq:lin}.
Thus, the middle component $v$ satisfies the linearized
equation.

The first row of~\eqref{eq:compat} contains the
coefficients $\beta_{[j]}$ without derivatives and can
be solved for them.
We shall need only one of the resulting formulas,
\begin{equation}\label{eq:betaalpha}
\beta_{[-1]}=a_{n,[-1]}
-\frac{D_n\alpha_{[0]}+a_n\alpha_{[-1]}}
{D_n\alpha_{[-1]}}.
\end{equation}
The remaining formulas are used as an additional check
of the results.

Determining the coefficients $\alpha_{[j]}$ directly
from~\eqref{eq:compat} requires solving a nonlinear
system of differential--difference
equations~\cite{Kh26}.
In the next section we propose a method for determining
these coefficients from known symmetries by solving
linear algebraic equations.

%=====================================================================
\section{Construction of Lax pairs from known symmetries}
\label{sec:method}
%=====================================================================

Let $v$ be the middle component of a solution $\Psi$
of the auxiliary linear system~\eqref{eq:pair3}.
We regard $v$ as a function of the spectral parameter
$\lambda$ and seek formal solutions near $\lambda=0$
and $\lambda=\infty$.

The key idea is to prescribe the first terms of these
formal solutions in terms of known symmetries
of~\eqref{eq:main} and to use them to determine the
unknown coefficients of the reduction.

This construction is motivated by the classical theory
of squared eigenfunctions.
For many integrable equations, suitable quadratic
combinations of solutions of a Lax pair satisfy the
linearized equation, and their formal expansions in
the spectral parameter generate symmetries of the
nonlinear equation~\cite{AKNS74,GD75}.

In our setting there is also a direct reason for
expecting symmetries to occur in these expansions.
The middle component $v$ of any solution
of~\eqref{eq:pair3} satisfies the linearized
equation~\eqref{eq:lin}, which does not contain
$\lambda$.
Consequently, each coefficient of a formal expansion
of $v$ satisfies~\eqref{eq:lin}.
Whenever such a coefficient is a local function of
the dynamical variables, it is a symmetry
of~\eqref{eq:main}.

We make the following two assumptions.

\begin{assumption}\label{as:ansatz}
The coefficients of the reduction~\eqref{eq:closure}
have the form
\begin{equation}\label{eq:ansatz}
\alpha_{[j]}=\alpha^0_{[j]}
+\frac1\lambda\,\alpha^1_{[j]},\qquad
\beta_{[j]}=\beta^0_{[j]}
+\lambda\,\beta^1_{[j]},\qquad j=-1,0,1,
\end{equation}
where the twelve functions
$\alpha^0_{[j]},\alpha^1_{[j]},
\beta^0_{[j]},\beta^1_{[j]}$
are independent of $\lambda$.
\end{assumption}

\begin{assumption}\label{as:genfun}
The system~\eqref{eq:pair3} admits two formal solutions
whose middle components have the expansions
\begin{equation}\label{eq:series}
\begin{aligned}
v&=\tau_0+\lambda\tau_1+\lambda^2\tau_2+\dots
&&(\lambda\to0),\\
v&=\theta_0+\lambda^{-1}\theta_1+\dots
&&(\lambda\to\infty),
\end{aligned}
\end{equation}
where $\tau_0,\tau_1,\dots$ are $x$-symmetries and
$\theta_0,\theta_1,\dots$ are $n$-symmetries
of~\eqref{eq:main}.
\end{assumption}

Both series are understood formally; no convergence
assumptions are required.
We use the same notation $v$ for the middle components
of the two formal solutions.

Since the linearized equation is linear and homogeneous,
any constant linear combination of symmetries is again
a symmetry.
Thus, given known $x$-symmetries $s_0,s_1,s_2,\dots$,
we seek the first coefficients of the expansions in
the form
\begin{equation}\label{eq:taus}
\tau_0=s_0,\qquad
\tau_1=c_1s_1,\qquad
\tau_2=c_2s_2+d\,s_1,\ \dots,\qquad
\theta_0=\rho_0+e\,s_0,
\end{equation}
where $\rho_0$ is a known $n$-symmetry and
$c_1,c_2,d,e$ are constants to be determined.

The term $e\,s_0$ allows for the addition of a classical
symmetry to $\rho_0$.
When $s_0$ is not an $n$-symmetry, this term can be
omitted or retained temporarily to check whether the
resulting equations force $e=0$.

The nonzero constant $c_1$ can be chosen arbitrarily,
since replacing $\lambda$ by $\kappa\lambda$ does not
change the form of~\eqref{eq:ansatz}.
In the examples below, we choose the leading term $s_0$
to be a classical symmetry.
We take $s_0=1$ if the equation is invariant under
$u_n\mapsto u_n+\varepsilon$, and $s_0=u_{n,x}$
otherwise.

For any function $v$, we compute $v_{[\pm1]}$ and
$v_{[\pm2]}$ using~\eqref{eq:chain} and introduce
the expressions
\begin{equation}\label{eq:LM}
\begin{aligned}
&L^0(v)=v_{[2]}-\textstyle\sum_j\alpha^0_{[j]}v_{[j]},
&\qquad&
L^1(v)=-\textstyle\sum_j\alpha^1_{[j]}v_{[j]},\\
&M^0(v)=v_{[-2]}-\textstyle\sum_j\beta^0_{[j]}v_{[j]},
&&
M^1(v)=-\textstyle\sum_j\beta^1_{[j]}v_{[j]},
\end{aligned}
\end{equation}
where $j=-1,0,1$ and $v_{[0]}=v$.
The reduction~\eqref{eq:closure} with the coefficients
given by~\eqref{eq:ansatz} can then be written as
\begin{equation}\label{eq:LM01}
L^0(v)+\frac1\lambda L^1(v)=0,\qquad
M^0(v)+\lambda M^1(v)=0 .
\end{equation}

For fixed coefficient functions, all four expressions
in~\eqref{eq:LM} are linear in $v$ and independent of
$\lambda$.
Conversely, for a prescribed function $v$, the
relations~\eqref{eq:LM01} are linear algebraic equations
for the unknown coefficient functions.

We substitute the first expansion~\eqref{eq:series}
into~\eqref{eq:LM01} and compare coefficients of like
powers of $\lambda$.
We then repeat the procedure for the second expansion.

Suppose that the first $N+1$ coefficients
$\tau_0,\dots,\tau_N$ of the first expansion are known,
together with the leading coefficient $\theta_0$ of
the second expansion.
We retain only those powers of $\lambda$ whose
coefficients do not involve the unknown terms
$\tau_{N+1}$ and $\theta_1$.
This gives
\begin{equation}\label{eq:eqs0}
\begin{aligned}
&L^1(\tau_0)=0,\qquad
L^0(\tau_j)+L^1(\tau_{j+1})=0
\quad (j=0,\dots,N-1),\\
&M^0(\tau_0)=0,\qquad
M^0(\tau_j)+M^1(\tau_{j-1})=0
\quad (j=1,\dots,N),
\end{aligned}
\end{equation}
and
\begin{equation}\label{eq:eqsinf}
L^0(\theta_0)=0,\qquad M^1(\theta_0)=0 .
\end{equation}

For example, substituting
$v=\tau_0+\lambda\tau_1+\dots$
into the first relation~\eqref{eq:LM01}, we obtain
$L^1(\tau_0)$ as the coefficient of $\lambda^{-1}$
and $L^0(\tau_0)+L^1(\tau_1)$ as the coefficient
of $\lambda^0$.
The coefficient of $\lambda^N$ cannot be used without
knowing $\tau_{N+1}$, since it contains the term
$L^1(\tau_{N+1})$.
In particular, truncating the series does not imply
that $L^0(\tau_N)=0$.

In the examples considered below, we use $N=1$
for (S1) and $N=2$ for (S14).

The functions $v_{[j]}$ corresponding to the known
symmetries are computed explicitly
using~\eqref{eq:chain}.
For fixed values of the constants entering
\eqref{eq:taus}, the unknown coefficient functions
enter~\eqref{eq:eqs0} and~\eqref{eq:eqsinf} linearly
and without derivatives or shifts.

Moreover, the equations involving $L^0$ and $L^1$
contain only $\alpha^0_{[j]}$ and $\alpha^1_{[j]}$,
whereas those involving $M^0$ and $M^1$ contain only
$\beta^0_{[j]}$ and $\beta^1_{[j]}$.
Thus, the system splits into two subsystems, one for
the coefficients $\alpha$ and the other for the
coefficients $\beta$.

%=====================================================================
\section{Example: equation (S1)}\label{sec:S1}
%=====================================================================

Consider the equation
\begin{equation}\label{eq:S1}
u_{n+1,x}+u_{n,x}=R_n\,(u_{n+1}-u_n),\qquad
R_n=\sqrt{u_{n+1}+u_n+2a},
\end{equation}
which is equation (S1) in the classification
\cite{Gar23}.
Here $a$ is a constant.

Put $\Delta_n=u_{n+1}-u_n$.
Instead of the shifts $u_{n+k}$, $k\ne0$, we use the
variables $R_{n+k}$, $k\in\mathbb Z$.
The independent variables are then
\begin{equation}\label{eq:S1vars}
u_n,\quad u_{n,x},\ u_{n,xx},\ \dots,\qquad
\dots,R_{n-1},R_n,R_{n+1},\dots .
\end{equation}
The shifts of $u_n$ are recovered from
$u_{n+1}=R_n^2-u_n-2a$,
$u_{n-1}=R_{n-1}^2-u_n-2a$ and their shifts.
Equation~\eqref{eq:S1} gives
$D_xR_n=\frac12\Delta_n$.
The expressions used below are rational in the
variables~\eqref{eq:S1vars}.

\subsection{Construction of the reduction}

The coefficients of the linearized equation
\eqref{eq:lin} are
\[
a_n=1,\qquad
b_n=\frac{2a+2u_n-3R_n^2}{2R_n},\qquad
c_n=\frac{R_n^2+2a+2u_n}{2R_n}.
\]
The quantities entering~\eqref{eq:chain}
and~\eqref{eq:AB} are
\[
\begin{gathered}
H_{n,[0]}=
\frac{(R_n+R_{n-1})(R_nR_{n-1}+2a+2u_n)}
{2R_nR_{n-1}},\\
K_{n,[0]}=2R_n,\qquad
a_{n,[-1]}=\frac{R_{n+1}}{R_n},
\end{gathered}
\]
\[
\begin{aligned}
b_{n-1,[1]}=-\frac{1}{2R_{n-1}E_{n-1}}\Bigl(
&2R_{n-1}^4+3R_{n-1}^3R_{n-2}\\
&-2R_{n-1}(R_{n-1}+R_{n-2})(a+u_n)\\
&+4(a+u_n)^2-4R_{n-1}u_{n,x}\Bigr),
\end{aligned}
\]
where
\[
E_{n-1}=R_{n-1}R_{n-2}+2u_{n-1}+2a.
\]
Both Laplace invariants are generically nonzero.

Equation~\eqref{eq:S1} admits the $x$-symmetries
\[
s_0=u_{n,x},\qquad
s_1=u_{n,xxx}-3u_nu_{n,x},
\]
where $s_1$ is the characteristic of the KdV flow,
and the $n$-symmetry~\cite[(18)]{Gar23}
\[
\rho_0=\frac{R_n-R_{n-1}}{R_n+R_{n-1}} .
\]

Since the radical in~\eqref{eq:S1} contains the sum
$u_{n+1}+u_n$, the equation is not invariant under
$u_n\mapsto u_n+\varepsilon$.
Consequently, $\sigma=1$ is not a symmetry, and we
choose the classical symmetry $\tau_0=s_0=u_{n,x}$
as the leading term of the expansion at $\lambda=0$.

We apply the method of Section~\ref{sec:method} with
$N=1$, using the expansions
\[
\begin{aligned}
v&=u_{n,x}+c_1\lambda\,s_1+\dots
&&(\lambda\to0),\\
v&=\rho_0+e\,u_{n,x}+\dots
&&(\lambda\to\infty).
\end{aligned}
\]
Here we temporarily retain the term $e\,u_{n,x}$
in the second expansion.

We allow the unknown coefficient functions
$\alpha^i_{[j]}$ and $\beta^i_{[j]}$ to depend on
$u_n$, $u_{n,x}$ and finitely many of the variables
$R_{n+k}$, $k\in\mathbb Z$, without prescribing
the form of this dependence.
We assume that they do not depend on
$u_{n,xx},u_{n,xxx},\dots$.

By~\eqref{eq:eqs0} and~\eqref{eq:eqsinf}, the equations
for $\alpha$ are
\begin{equation}\label{eq:S1A}
L^1(s_0)=0,\qquad
L^0(s_0)+c_1L^1(s_1)=0,\qquad
L^0(\rho_0+e\,s_0)=0,
\end{equation}
and the equations for $\beta$ are
\begin{equation}\label{eq:S1B}
M^0(s_0)=0,\qquad
M^1(s_0)+c_1M^0(s_1)=0,\qquad
M^1(\rho_0+e\,s_0)=0 .
\end{equation}

The functions $v_{[j]}$ needed here are listed in
Appendix~\ref{app:S1}.
Splitting with respect to
$u_{n,xx},\dots,u_{n,xxxxx}$ yields nine linear
algebraic equations from~\eqref{eq:S1A} and eight
from~\eqref{eq:S1B}.

Under the above assumptions on the dependence of the
coefficients, the system has a unique solution for
each fixed $c_1\ne0$.
In particular, it follows that $e=0$.
For $c_1=-\frac14$, we obtain
\begin{equation}\label{eq:S1alpha}
\begin{aligned}
\alpha_{[-1]}&=\frac{4u_{n,x}}{\lambda R_n\Delta_n},
\qquad
\alpha_{[0]}=-\frac4\lambda
-\frac{u_{n,x}(R_n+R_{n-1})^2}{R_{n-1}\Delta_n},\\
\alpha_{[1]}&=\frac{2u_{n,x}}{E_{n-1}}
-\frac{2u_{n,x}}{\Delta_n}
-\frac{2R_{n-1}^2(R_{n-1}+R_{n-2})}{E_{n-1}},
\end{aligned}
\end{equation}
and
\begin{equation}\label{eq:S1beta}
\begin{aligned}
\beta_{[-1]}&=
\frac{R_{n+1}(u_{n+2}-u_n)}{R_n\Delta_n}
+\frac{\lambda R_{n+1}(R_n+R_{n+1})^2}{4R_n},\\
\beta_{[1]}&=
-\frac{\lambda R_{n+1}(u_{n+2}-u_n)}{2\Delta_n},\\
\beta_{[0]}&=
-\frac{\lambda R_{n+1}(u_{n+2}-u_n)
(R_n+R_{n-1})^2}{4R_{n-1}\Delta_n}\\
&\quad
-\frac{\lambda R_{n+1}(R_n+R_{n+1})
(R_n-R_{n+1}+2R_{n-1})}{4R_{n-1}} .
\end{aligned}
\end{equation}

For other nonzero values of $c_1$, the corresponding
expressions are obtained by replacing $\lambda$ with
$-4c_1\lambda$.

Substituting~\eqref{eq:S1alpha} and~\eqref{eq:S1beta}
into~\eqref{eq:AB}, we verified that the compatibility
condition~\eqref{eq:compat} holds identically in
$\lambda$ on solutions of~\eqref{eq:S1}.
Thus, the relations~\eqref{eq:closure} define a
reduction of the Laplace sequence, and~\eqref{eq:pair3}
is a $3\times3$ Lax pair for~\eqref{eq:S1}.

For completeness, we describe the order in which the
equations are solved.
The coefficient of $u_{n,xx}$ in $L^1(s_0)$ gives
$\alpha^1_{[1]}=0$.
The coefficient of $u_{n,xxx}$ in the second equation
of~\eqref{eq:S1A} gives $\alpha^1_{[0]}=1/c_1$.
The remaining terms of $L^1(s_0)$ then give
\[
\alpha^1_{[-1]}=-\frac{u_{n,x}}{c_1R_n\Delta_n}.
\]
The coefficient of $u_{n,xx}$ in the second equation
determines $\alpha^0_{[1]}$.
The coefficient of $u_{n,xxx}$ in the third equation
is equal to $e$ times a nonzero factor, so $e=0$.

The remaining terms of the second and third equations
yield two linear equations for $\alpha^0_{[-1]}$
and $\alpha^0_{[0]}$.
Solving these equations, we obtain
$\alpha^0_{[-1]}=0$ and the expression for
$\alpha^0_{[0]}$ given in~\eqref{eq:S1alpha}.

The equations~\eqref{eq:S1B} are solved in a similar
way.
First, we obtain $\beta^0_{[1]}=\beta^0_{[0]}=0$.
Next, $\beta^0_{[-1]}$ is determined from
$M^0(s_0)=0$.
We then find $\beta^1_{[1]}$ and finally solve a linear
system for $\beta^1_{[-1]}$ and $\beta^1_{[0]}$.
All remaining equations are satisfied identically.

\subsection{Recursion operators}

We now derive a scalar equation for $v$ in each
direction from the $3\times3$ Lax pair.
These equations allow us to identify the corresponding
recursion operators.

We follow the procedure of~\cite[(3.10)--(3.12)]{Kh26}:
the auxiliary functions are eliminated from the Lax
pair, and the resulting scalar equations are integrated
with respect to $x$ or summed with respect to $n$.
The construction of recursion operators from
parameter-dependent linear equations compatible with
the linearized equation was developed
in~\cite{HK18,HK18b}.

\subsubsection*{The $x$-direction}

We use the three rows of the system $\Psi_x=A\Psi$
in turn.
Below we write $u=u_n$, $u_x=u_{n,x}$, $v=v_n$,
$v_x=v_{n,x}$, etc.

The second row gives
\begin{equation}\label{eq:S1row2}
v_{[1]}=v_x+b_{n-1}v .
\end{equation}
Combining the first row,
\[
D_x(v_{[1]})=
(\alpha_{[1]}-b_{n-1,[1]})v_{[1]}
+\alpha_{[0]}v+\alpha_{[-1]}v_{[-1]},
\]
with~\eqref{eq:S1row2}, we obtain
\begin{equation}\label{eq:vm1x}
\begin{gathered}
\alpha_{[-1]}v_{[-1]}=v_{xx}+p_1v_x+p_0v,\\
\begin{aligned}
p_1&=b_{n-1}+b_{n-1,[1]}-\alpha_{[1]},\\
p_0&=D_x(b_{n-1})
+(b_{n-1,[1]}-\alpha_{[1]})\,b_{n-1}
-\alpha_{[0]} .
\end{aligned}
\end{gathered}
\end{equation}

For~\eqref{eq:S1}, this gives
\[
p_1=\frac{2u_x}{\Delta_n},\qquad
p_0=\frac4\lambda-2(u+a)
+\frac{2R_nu_x}{\Delta_n}.
\]
Substituting~\eqref{eq:vm1x} into the third row,
\[
D_x(v_{[-1]})=-K_{n,[0]}v-b_nv_{[-1]},
\]
we obtain the third-order equation
\begin{equation}\label{eq:S1ode}
v_{xxx}-\frac{u_{xx}}{u_x}\,v_{xx}
-(2u+\mu)\,v_x
+\Bigl((2u+\mu)\frac{u_{xx}}{u_x}-3u_x\Bigr)v=0,
\qquad \mu=2a-\frac4\lambda .
\end{equation}

Let $D_x^{-1}$ denote integration with respect to $x$.
A direct calculation shows that~\eqref{eq:S1ode}
can be written as
\begin{equation}\label{eq:S1fact}
u_x\,D_x\Bigl[
\frac1{u_x}
\bigl(v_{xx}-2uv-u_xD_x^{-1}v-\mu v\bigr)
\Bigr]=0 .
\end{equation}
For $u_x\ne0$, the expression in square brackets is
independent of $x$.
Denoting it by $C$, we obtain
\[
v_{xx}-2uv-u_x\bigl(D_x^{-1}v+C\bigr)-\mu v=0 .
\]
Since $D_x^{-1}v$ is defined up to an additive constant,
we can absorb $C$ into the integral.
This yields the spectral equation
\begin{equation}\label{eq:S1Rx}
\mathcal R_xv=\Bigl(2a-\frac4\lambda\Bigr)v,\qquad
\mathcal R_x=D_x^2-2u_n-u_{n,x}D_x^{-1}.
\end{equation}
Thus, we recover the classical recursion operator of
the KdV equation
$u_t=u_{xxx}-3uu_x$~\cite{Olv93}.

\subsubsection*{The $n$-direction}

We now use the rows of the system $D_n\Psi=B\Psi$.
The second row gives
$v_{[-1]}=v_{n+1}+a_nv_n$.
The third row then expresses $\beta_{[1]}v_{[1]}$
in terms of $v_{n+2}$, $v_{n+1}$ and $v_n$.
Substituting this expression into the first row and
shifting $n\mapsto n-1$, we obtain the scalar
four-point equation
\begin{equation}\label{eq:diff4}
v_{n+2}+\gamma_1v_{n+1}+\gamma_0v_n
+\gamma_{-1}v_{n-1}=0 .
\end{equation}

For~\eqref{eq:S1}, its coefficients depend only on
$R_{n-1},R_n,R_{n+1}$ and the spectral parameter:
\begin{equation}\label{eq:S1gamma}
\begin{aligned}
\gamma_1&=
\frac{(R_n+R_{n+1})
(R_{n-1}^2-R_n^2-R_nR_{n+1}+R_{n+1}^2)}
{R_n(R_{n-1}^2-R_n^2)}\\
&\quad-\lambda\frac{R_{n+1}(R_n+R_{n+1})^2}{4R_n},\\
\gamma_0&=
\frac{R_{n+1}
(R_{n-1}^2-R_{n-1}R_n-R_n^2+R_{n+1}^2)}
{R_{n-1}R_n(R_{n-1}-R_n)}\\
&\quad+\lambda
\frac{R_{n+1}(R_{n-1}+R_n)(R_n^2-R_{n+1}^2)}
{4R_n(R_{n-1}-R_n)},\\
\gamma_{-1}&=
-\frac{R_{n+1}(R_n^2-R_{n+1}^2)}
{R_{n-1}(R_{n-1}^2-R_n^2)} .
\end{aligned}
\end{equation}

Equation~\eqref{eq:diff4} can be rewritten as
\begin{equation}\label{eq:S1Fg}
\frac1{F_n}
\bigl(v_{n+2}+\gamma^0_1v_{n+1}
+\gamma^0_0v_n+\gamma_{-1}v_{n-1}\bigr)
=\lambda\,(g_{n+1}v_{n+1}-g_nv_n),
\end{equation}
where
\[
F_n=\frac{R_{n+1}(u_n-u_{n+2})}{4R_n},\qquad
g_n=\frac{R_{n-1}+R_n}{R_{n-1}-R_n},
\]
and $\gamma^0_1$, $\gamma^0_0$ denote the
$\lambda$-independent parts of $\gamma_1$ and
$\gamma_0$, respectively.

The right-hand side of~\eqref{eq:S1Fg} is equal to
$\lambda(D_n-1)(g_nv_n)$.
We apply the formal inverse difference operator
$(D_n-1)^{-1}$ to~\eqref{eq:S1Fg} and divide by
$g_n$.
The shifted terms are extracted from the sum using
the identity
\begin{equation}\label{eq:sumrule}
(D_n-1)^{-1}(h_{n+1})
=h_n+(D_n-1)^{-1}(h_n).
\end{equation}

The resulting spectral equation is
$\mathcal R_nv=\lambda v$, where
\begin{equation}\label{eq:S1Rn}
\begin{aligned}
\mathcal R_nv={}&
\frac{4R_{n-1}}{R_n(R_n+R_{n-1})^2}\,v_{n+1}
+B_nv_n\\
&+\frac{4R_n}{R_{n-1}(R_n+R_{n-1})^2}\,v_{n-1}\\
&+\frac{R_{n-1}-R_n}{R_{n-1}+R_n}\,
(D_n-1)^{-1}\bigl(\Sigma_nv_n\bigr),
\end{aligned}
\end{equation}
with
\[
\begin{gathered}
B_n=
-\frac{4\bigl(R_n(R_n-R_{n-1})
-R_{n-1}(R_{n-1}+R_{n-2})\bigr)}
{R_nR_{n-1}(R_n+R_{n-1})(R_{n-1}+R_{n-2})},\\
\Sigma_n=
\frac{4}{R_n(R_n+R_{n+1})}
+\frac{4}{R_{n-1}R_n}
+\frac{4}{R_{n-1}(R_{n-1}+R_{n-2})}.
\end{gathered}
\]

Let us illustrate the action of $\mathcal R_n$ on
the known symmetries.
For the classical symmetry $u_{n,x}$, we obtain
\[
\mathcal R_n(u_{n,x})=0.
\]
For $\rho_0$, using
\[
(D_n-1)^{-1}(\Sigma_n\rho_0)=
-\frac{4(R_n+R_{n-2})}
{R_{n-1}(R_{n-1}+R_{n-2})(R_{n-1}+R_n)},
\]
we obtain, up to a multiple of $\rho_0$,
\[
\mathcal R_n(\rho_0)=\rho_1=
\frac{8}{(R_n+R_{n-1})^2}
\Bigl(
\frac{R_n}{R_{n-1}+R_{n-2}}
-\frac{R_{n-1}}{R_n+R_{n+1}}
\Bigr).
\]
Direct substitution into~\eqref{eq:lin} confirms
that $\rho_1$ is a higher-order $n$-symmetry
of~\eqref{eq:S1}.

\subsection{Construction of a $2\times2$ Lax pair}

We next construct a $2\times2$ Lax pair associated
with the $3\times3$ system obtained above.

Put $W=D_x^{-1}v$, so that $v=W_x$.
By~\eqref{eq:S1Rx},
\[
W=\frac{v_{xx}-(2u_n+\mu)v}{u_{n,x}}.
\]
Thus, $W$ can be expressed without integration.
Using~\eqref{eq:S1row2} and~\eqref{eq:vm1x}, we
express it in terms of the components of $\Psi$:
\begin{equation}\label{eq:S1W}
\begin{aligned}
W={}&-\frac2{\Delta_n}\,v_{[1]}
-\frac{2R_nR_{n-1}+R_{n-1}^2+2a+2u_n}
{R_{n-1}\Delta_n}\,v\\
&+\frac4{\lambda R_n\Delta_n}\,v_{[-1]},
\qquad \Delta_n=u_{n+1}-u_n .
\end{aligned}
\end{equation}

Substituting $v=W_x$ into~\eqref{eq:S1Rx}, we obtain
\begin{equation}\label{eq:S1Weq}
W_{xxx}-4q_nW_x-2q_{n,x}W=0,\qquad
q_n=\frac{u_n+a}2-\frac1\lambda .
\end{equation}

It is well known that~\eqref{eq:S1Weq} is satisfied
by products of solutions of the Schr\"odinger equation
$\phi_{n,xx}=q_n\phi_n$~\cite{GD75}.
In particular, if $\phi_{n,xx}=q_n\phi_n$ and
$W=\phi_n^2$, then
\[
\begin{gathered}
W_x=2\phi_n\phi_{n,x},\qquad
W_{xx}=2\phi_{n,x}^2+2q_n\phi_n^2,\\
W_{xxx}=8q_n\phi_n\phi_{n,x}
+2q_{n,x}\phi_n^2,
\end{gathered}
\]
and~\eqref{eq:S1Weq} holds.

A similar passage from a third-order scalar equation
to a $2\times2$ Lax pair by means of squared
eigenfunctions was used
in~\cite[(3.13)--(3.20)]{Kh26}.
In that case, the function $v$ itself is represented
as a square, whereas in the present case this
representation applies to its integral $W$.

It follows that $v=W_x=(\phi_n^2)_x$
satisfies~\eqref{eq:S1Rx}.
Since the corresponding scalar equation involves
only $x$-derivatives, the function $\kappa_nv$
is also a solution for any $\kappa_n$ depending
only on $n$.
We therefore seek a solution in the form
\[
v=\kappa_n(\phi_n^2)_x,
\]
where the factor $\kappa_n$ is determined below
from the $n$-part of the system.

It remains to determine the relation between
$\phi_{n+1}$ and $\phi_n$.
We make the ansatz
\[
\phi_{n+1}=\phi_{n,x}+\chi_n\phi_n
\]
with an unknown function $\chi_n$.
The function $\phi_{n+1}$ must satisfy
$\phi_{n+1,xx}=q_{n+1}\phi_{n+1}$.
Differentiating twice and using
$\phi_{n,xx}=q_n\phi_n$, we obtain
\[
\begin{aligned}
\phi_{n+1,xx}-q_{n+1}\phi_{n+1}
={}&\bigl(2\chi_{n,x}+q_n-q_{n+1}\bigr)\phi_{n,x}\\
&+\bigl(\chi_{n,xx}+q_{n,x}
+\chi_n(q_n-q_{n+1})\bigr)\phi_n.
\end{aligned}
\]
Both coefficients must vanish.

Since $q_{n+1}-q_n=\frac12\Delta_n$ and
$D_xR_n=\frac12\Delta_n$, the first coefficient gives
$\chi_n=\frac12R_n+C$, where $C$ is independent of $x$.
The second coefficient then becomes
\[
\frac14\bigl(u_{n+1,x}+u_{n,x}-R_n\Delta_n\bigr)
-\frac12C\Delta_n.
\]
By~\eqref{eq:S1}, this expression vanishes identically
for $C=0$.

We thus obtain the linear system
\begin{equation}\label{eq:S1Lax}
\phi_{n,xx}=q_n\phi_n,\qquad
\phi_{n+1}=\phi_{n,x}+\frac12R_n\phi_n,\qquad
q_n=\frac{u_n+a}2-\frac1\lambda ,
\end{equation}
whose compatibility condition is~\eqref{eq:S1}.

In matrix form, the vector
$\Phi_n=(\phi_n,\phi_{n,x})^{\mathsf T}$
satisfies
\[
\Phi_{n,x}=U_n\Phi_n,\qquad
\Phi_{n+1}=V_n\Phi_n,
\]
where
\[
U_n=\left(\begin{array}{cc}
0&1\\
q_n&0
\end{array}\right),\qquad
V_n=\left(\begin{array}{cc}
\frac12R_n&1\\
q_n+\frac14\Delta_n&\frac12R_n
\end{array}\right).
\]

For every solution $\phi_n$ of~\eqref{eq:S1Lax},
the functions
\begin{equation}\label{eq:S1Psi}
\begin{aligned}
v={}&\lambda^n(\phi_n^2)_x,\\
v_{[1]}={}&\lambda^n\bigl(
2\phi_{n,x}^2+2q_n\phi_n^2
+2b_{n-1}\phi_n\phi_{n,x}\bigr),\\
v_{[-1]}={}&\lambda^nR_n
\bigl(\lambda\phi_{n+1}^2-\phi_n^2\bigr)
\end{aligned}
\end{equation}
satisfy the $3\times3$ system~\eqref{eq:pair3}.

Here $v_{[1]}$ is obtained from $v$
using~\eqref{eq:S1row2}.
To determine the factor $\kappa_n$ introduced above,
we substitute $v=\kappa_n(\phi_n^2)_x$ into the
$n$-part of~\eqref{eq:pair3}.
This gives $\kappa_{n+1}=\lambda\kappa_n$ and hence
$\kappa_n=\lambda^n$, up to a constant factor that
can be omitted since the system is linear.

Thus, the solutions of the $3\times3$ system are
related explicitly to squared eigenfunctions of
the $2\times2$ Lax pair.

\subsection{Relation to a known equation}

Equation~\eqref{eq:S1} is related by a differential
substitution to the integrable equation
\begin{equation}\label{eq:Kh31}
y_{n+1,x}=-y_{n,x}-(y_{n+1}-y_n)^2
\end{equation}
studied in~\cite{Yam90,Gar23,Kh26}.
Indeed, if $y_n$ satisfies~\eqref{eq:Kh31}, then
$u_n=-4y_{n,x}-a$ satisfies~\eqref{eq:S1}, with
$R_n=2(y_n-y_{n+1})$.

Under this substitution, the $2\times2$ Lax
pair~\eqref{eq:S1Lax} coincides with the Lax pair
obtained in~\cite[(3.20)]{Kh26}.
The recursion operator~\eqref{eq:S1Rx} is the
classical KdV recursion operator.

Thus, this example illustrates how the proposed
method recovers known integrability structures while
providing an explicit reduction of the Laplace
sequence and a recursion operator in the $n$-direction
directly in the original variables.
To the best of our knowledge, the reduction
\eqref{eq:S1alpha}, \eqref{eq:S1beta} and the
operator~\eqref{eq:S1Rn} have not previously been
presented in this form.

%=====================================================================
\section{Example: equation (S14)}\label{sec:S14}
%=====================================================================

Our second example illustrates several features of
the method that do not occur in the preceding case.
In particular, the expansion at $\lambda=0$ starts
with a different classical symmetry, and an additional
term of this expansion is required to determine the
reduction.

In the classification~\cite{Gar23}, equation (S14)
is the family
\[
\sqrt{u_{n+1,x}}\pm\sqrt{u_{n,x}}
=\pm b_2\sqrt{(u_n-u_{n+1}+a)^2-b}.
\]
The parameter $a$ can be eliminated by the
transformation $u_n\mapsto u_n+a\,n$~\cite{Gar23},
and $b_2$ can be normalized by rescaling $x$.
We consider the following case:
\begin{equation}\label{eq:S14}
\sqrt{u_{n+1,x}}+\sqrt{u_{n,x}}
=\sqrt{(u_{n+1}-u_n)^2-b},\qquad b\ne0 .
\end{equation}

Introduce the notation
\[
\begin{gathered}
w_n=\sqrt{u_{n,x}},\qquad
\Delta_k=u_{k+1}-u_k,\qquad
S_k=\sqrt{\Delta_k^2-b},\\
P_{ij}=\Delta_i\Delta_j+S_iS_j+b,
\end{gathered}
\]
with the branches chosen so that~\eqref{eq:S14}
takes the form
\[
w_{n+1}+w_n=S_n.
\]

The equation, its symmetries and the coefficient
functions considered below depend on the shifts
of $u_n$ only through the differences $\Delta_k$.
To eliminate the radicals $S_k$, we use a rational
parametrization of the hyperbola
$\Delta^2-S^2=b$.

Since
\[
(\Delta_k+S_k)(\Delta_k-S_k)=b,
\]
we set $\Delta_k+S_k=2t_k$.
It follows that $\Delta_k-S_k=b/(2t_k)$, and hence
\begin{equation}\label{eq:S14t}
\Delta_k=t_k+\frac b{4t_k},\qquad
S_k=t_k-\frac b{4t_k},\qquad
t_k=\tfrac12(\Delta_k+S_k).
\end{equation}

Thus, the independent variables are $t_{n+k}$,
$k\in\mathbb Z$, and
$w_n,w_{n,x},w_{n,xx},\dots$.
Equation~\eqref{eq:S14} gives
\[
D_xt_k=t_k(w_{k+1}-w_k),\qquad
w_{n+1}=S_n-w_n,\qquad
w_{n-1}=S_{n-1}-w_n .
\]

To simplify the expressions below, we also introduce
the abbreviations
\[
r_k=4t_k^2-b,\qquad
p_{ij}=4t_it_j+b,\qquad
\bar p_{ij}=4t_it_j-b.
\]
In this notation,
\[
S_k=\frac{r_k}{4t_k},\qquad
P_{ij}=\frac{p_{ij}^2}{8t_it_j}.
\]

\subsection{Construction of the reduction}

Writing~\eqref{eq:S14} in the form
$u_{n+1,x}=(S_n-w_n)^2$, we obtain the coefficients
of the linearized equation~\eqref{eq:lin}:
\[
a_n=\frac{w_{n+1}}{w_n},\qquad
b_n=-\frac{2w_{n+1}\Delta_n}{S_n},\qquad
c_n=-b_n .
\]
The quantities entering~\eqref{eq:chain}
and~\eqref{eq:AB} are
\[
\begin{gathered}
H_{n,[0]}=
\frac{2w_{n+1}
(\Delta_nS_{n-1}+S_n\Delta_{n-1})}
{S_nS_{n-1}},\\
K_{n,[0]}=
\frac{S_n(\Delta_nw_n+w_{n,x})}{w_n^2},\\
a_{n,[-1]}=
\frac{w_nS_{n+1}
(\Delta_{n+1}w_{n+1}+w_{n+1,x})}
{w_{n+1}S_n(\Delta_nw_n+w_{n,x})},\\
w_{n+1,x}=\Delta_n(w_{n+1}-w_n)-w_{n,x},
\end{gathered}
\]
\[
\begin{aligned}
b_{n-1,[1]}={}&-\Delta_{n-1}
-\frac{S_{n-1}(\Delta_{n-1}+\Delta_{n-2})}
{S_{n-1}+S_{n-2}}\\
&+\frac{2w_n\Delta_{n-1}}{S_{n-1}}
-\frac{w_{n,x}}{w_n}.
\end{aligned}
\]

Unlike in the case of (S1), the invariant $K_{n,[0]}$
and the coefficient $a_{n,[-1]}$ contain the derivative
$w_{n,x}$.

Equation~\eqref{eq:S14} admits the $x$-symmetries
\[
\begin{gathered}
s_0=1,\qquad s_1=u_{n,x}=w_n^2,\\
s_2=\sigma_3=
u_{n,xxx}-\frac{3u_{n,xx}^2}{4u_{n,x}}
-3u_{n,x}^2
=2w_nw_{n,xx}-w_{n,x}^2-3w_n^4
\end{gathered}
\]
(cf.~\cite[(14)]{Gar23}) and the $n$-symmetry
\cite[(52)]{Gar23}
\[
\rho_0=
\frac{S_{n-1}S_n-\Delta_{n-1}\Delta_n-b}
{\Delta_{n-1}+\Delta_n}
=-\frac{2b\,(t_n+t_{n-1})}{p_{n,n-1}},
\]
where the sign of $S_{n-1}S_n$ corresponds to our
choice of branches.

If $u_t=\sigma_3$, then $w=w_n$ satisfies the mKdV
equation
\[
w_t=w_{xxx}-6w^2w_x.
\]
Since $f$ depends on $u_{n+1}$ and $u_n$ only through
the difference $u_{n+1}-u_n$, the classical symmetry
$\sigma=1$ exists.
We therefore choose $\tau_0=s_0=1$ as the leading
term of the expansion at $\lambda=0$.

We apply the method of Section~\ref{sec:method} with
$N=2$, using the expansions
\[
\begin{aligned}
v={}&1+c_1\lambda\,u_{n,x}
+\lambda^2\bigl(c_2\sigma_3+d\,u_{n,x}\bigr)
+\dots
&&(\lambda\to0),\\
v={}&\rho_0+e+\dots
&&(\lambda\to\infty).
\end{aligned}
\]

We allow the unknown coefficients $\alpha^i_{[j]}$
to depend on $w_n$ and finitely many of the variables
$t_{n+k}$, $k\in\mathbb Z$, without prescribing the
form of this dependence.
We assume that they do not depend on
$w_{n,x},w_{n,xx},\dots$.

The coefficients $\beta^i_{[j]}$ are also allowed
to depend on $w_{n,x}$, but not on
$w_{n,xx},w_{n,xxx},\dots$.
This additional dependence is suggested
by~\eqref{eq:betaalpha}, since $a_{n,[-1]}$
depends on $w_{n,x}$.

By~\eqref{eq:eqs0} and~\eqref{eq:eqsinf}, the equations
for $\alpha$ are
\begin{equation}\label{eq:S14A}
\begin{gathered}
L^1(1)=0,\qquad
L^0(1)+c_1L^1(u_{n,x})=0,\\
c_1L^0(u_{n,x})
+L^1(c_2\sigma_3+d\,u_{n,x})=0,\qquad
L^0(\rho_0+e)=0,
\end{gathered}
\end{equation}
and the equations for $\beta$ are
\begin{equation}\label{eq:S14B}
\begin{gathered}
M^0(1)=0,\qquad
M^1(1)+c_1M^0(u_{n,x})=0,\\
c_1M^1(u_{n,x})
+M^0(c_2\sigma_3+d\,u_{n,x})=0,\qquad
M^1(\rho_0+e)=0 .
\end{gathered}
\end{equation}

The functions $v_{[j]}$ needed here are listed in
Appendix~\ref{app:S14}.
Splitting~\eqref{eq:S14A} with respect to
$w_{n,x},w_{n,xx},\dots$ yields nine equations.
Splitting~\eqref{eq:S14B} with respect to
$w_{n,xx},w_{n,xxx},\dots$ yields six equations.

Under the above assumptions on the dependence of
the coefficients, the system has a unique solution
for each fixed $c_1\ne0$.
The constants are determined as
\[
c_2=-\frac{c_1^2}2,\qquad
d=\frac{b\,c_1^2}2,\qquad
e=0.
\]
For $c_1=\frac12$, the resulting coefficients are
\begin{equation}\label{eq:S14alpha}
\begin{aligned}
\alpha_{[-1]}&=\frac{4w_n}{\lambda S_n},\\
\alpha_{[0]}&=-\frac4\lambda
-\frac{2w_nP_{n,n-1}}{S_{n-1}},\\
\alpha_{[1]}&=-(u_{n+1}-u_{n-1})
-\frac{S_{n-1}(u_n-u_{n-2})}{S_{n-1}+S_{n-2}},
\end{aligned}
\end{equation}
and
\begin{equation}\label{eq:S14beta}
\begin{aligned}
\beta_{[-1]}&=
\frac{w_nS_{n+1}(u_{n+2}-u_n)}
{S_n(\Delta_nw_n+w_{n,x})}
+\frac{\lambda S_{n+1}P_{n,n+1}}{2S_n},\\
\beta_{[1]}&=
-\frac{\lambda S_{n+1}(u_{n+2}-u_n)}{4w_n},\\
\beta_{[0]}&=
-\frac\lambda2\,S_{n+1}
\Bigl(
\frac{P_{n,n+1}}{w_n}
+\frac{\Delta_{n-1}(u_{n+2}-u_n)}{S_{n-1}}
+S_n-S_{n+1}
\Bigr).
\end{aligned}
\end{equation}

For other nonzero values of $c_1$, the corresponding
expressions are obtained by replacing $\lambda$ with
$2c_1\lambda$.

We verified by direct substitution that the
compatibility condition~\eqref{eq:compat} holds
identically in $\lambda$ on solutions
of~\eqref{eq:S14}.
Thus, the relations~\eqref{eq:closure} define a
reduction of the Laplace sequence, and~\eqref{eq:pair3}
is a $3\times3$ Lax pair for~\eqref{eq:S14}.

We now describe the main steps in the solution of
the algebraic equations.
The coefficient of $w_{n,x}$ in the second equation
of~\eqref{eq:S14A} and the coefficient of $w_{n,xx}$
in the third equation give
\[
\alpha^1_{[1]}=0,\qquad
\alpha^1_{[0]}=\frac{c_1}{c_2}.
\]
The first equation then gives
\[
\alpha^1_{[-1]}=
-\frac{c_1}{c_2}\frac{w_n}{S_n},
\]
and the coefficient of $w_{n,x}$ in the third
equation yields
\[
\alpha^0_{[1]}=
-(\Delta_n+\Delta_{n-1})
-\frac{S_{n-1}(\Delta_{n-1}+\Delta_{n-2})}
{S_{n-1}+S_{n-2}} .
\]

The remaining terms of the second equation, together
with the fourth equation, give two linear equations
for $\alpha^0_{[0]}$ and $\alpha^0_{[-1]}$.
Their solution depends on the unknown constants.
In particular,
\[
\alpha^0_{[-1]}=
\Omega_n\Bigl(
\Bigl(1+\frac{2c_2}{c_1^2}\Bigr)\rho_0+e
\Bigr),
\]
where $\Omega_n$ is an explicitly determined nonzero
function.

We substitute the resulting expressions into the
remaining terms of the third equation.
The result must vanish identically in the dynamical
variables.
Collecting the coefficients of the monomials in
$t_{n+k}$ and $w_n$, while treating $b$ as a parameter,
we obtain polynomial equations for $c_2,d,e$.
Their only solution is
\[
c_2=-\frac{c_1^2}{2},\qquad
d=\frac{bc_1^2}{2},\qquad
e=0.
\]
In particular, $\alpha^0_{[-1]}=0$.

For~\eqref{eq:S14B}, the coefficients of $w_{n,xxx}$
and $w_{n,xx}$ in the third equation give
\[
\beta^0_{[1]}=\beta^0_{[0]}=0.
\]
The first equation yields
\[
\beta^0_{[-1]}=\frac{v_{[-2]}(1)}{v_{[-1]}(1)},
\]
and the remaining three equations form a uniquely
solvable linear system for $\beta^1_{[j]}$.

Let us emphasize several differences between this
example and (S1).

First, the constants $c_2$, $d$ and $e$ are
determined by the requirement that the resulting
relations hold identically in the dynamical variables.
In particular, the equality $\alpha^0_{[-1]}=0$
is a consequence of these relations rather than an
additional assumption.

Second, splitting with respect to $w_{n,x}$ is
essential for determining the constants.
Without this splitting, there are only six equations
for the six unknown functions $\alpha^i_{[j]}$.

Finally, the choice of the leading symmetry is crucial.
If one starts the expansion with
$\tau_0=u_{n,x}$ and $\tau_1=c_1\sigma_3$, as in
the preceding example, the first two equations for
the coefficients $\alpha^i_{[j]}$ are already
inconsistent within the chosen ansatz.

\subsection{Recursion operators}

\subsubsection*{The $x$-direction}

We repeat the procedure of Section~\ref{sec:S1}.
Formula~\eqref{eq:vm1x} gives
\[
p_1=\Delta_n-\frac{w_x}{w},\qquad
p_0=2S_nw-4w^2+\frac4\lambda,
\]
where $w=w_n$ and $w_x=w_{n,x}$.
Substituting these expressions into the third row
of the system $\Psi_x=A\Psi$, we obtain
\begin{equation}\label{eq:S14ode}
\begin{gathered}
v_{xxx}-\frac{2w_x}{w}\,v_{xx}
-\Bigl(
4w^2+\frac{w_{xx}}{w}
-\frac{2w_x^2}{w^2}+\mu
\Bigr)v_x-4ww_xv=0,\\
\mu=b-\frac4\lambda .
\end{gathered}
\end{equation}

In this case, the parameter $\mu$ multiplies only
$v_x$.
A direct calculation shows that~\eqref{eq:S14ode}
can be written as $\mathcal L_3v=\mu v_x$, where
\begin{equation}\label{eq:S14L3}
\mathcal L_3v=
2w\,D_x^2\Bigl(\frac{v_x}{2w}\Bigr)
-2D_x(w^2v)-2w^2v_x .
\end{equation}
Integrating once with respect to $x$, we obtain
\begin{equation}\label{eq:S14Rx}
\begin{gathered}
\mathcal R_xv=\Bigl(b-\frac4\lambda\Bigr)v,\\
\mathcal R_xv=
D_x^{-1}\Bigl(2w\,D_x^2\Bigl(\frac{v_x}{2w}\Bigr)\Bigr)
-2w^2v-2D_x^{-1}\bigl(w^2v_x\bigr).
\end{gathered}
\end{equation}

The operator $\mathcal R_x$ is related to the classical
recursion operator
\[
D_x^2-4w^2-4w_xD_x^{-1}w
\]
of the mKdV equation~\cite{Olv93,Wan02} by the
change of variables $u_{n,x}=w^2$.

Up to integration constants, its action on the first
two symmetries is given by
\[
\mathcal R_x(1)=-2u_{n,x},\qquad
\mathcal R_x(u_{n,x})=\sigma_3.
\]

The presence of the constant $b$ in the eigenvalue
$b-4/\lambda$ explains the appearance of the
additional term $d\,u_{n,x}$ in $\tau_2$.
Indeed, substituting
\[
v=\tau_0+\lambda\tau_1+\lambda^2\tau_2+\dots
\]
into $\mathcal R_xv=(b-4/\lambda)v$ and comparing
coefficients of like powers of $\lambda$, we obtain
\[
\tau_{k+1}=\frac14(b\tau_k-\mathcal R_x\tau_k).
\]
With $\tau_0=1$, this gives
\[
\tau_1=\frac12u_{n,x}+\frac b4,\qquad
\tau_2=-\frac18\sigma_3+\frac b4u_{n,x}
+\frac{b^2}{16}.
\]

Dividing $v$ by the formal series
\[
1+\frac b4\lambda+\frac{b^2}{16}\lambda^2+\dots,
\]
which does not change the homogeneous linear equations,
removes the constant terms and gives
\[
\tau_1=\frac12u_{n,x},\qquad
\tau_2=-\frac18(\sigma_3-b\,u_{n,x}).
\]
These expressions agree with the values
$c_1=\frac12$, $c_2=-\frac18$ and $d=\frac b8$
obtained above.

Thus, the coefficients determined from the reduction
equations agree with those predicted by the recursion
operator, although the latter was not used in their
determination.

\subsubsection*{The $n$-direction}

As in Section~\ref{sec:S1}, eliminating the auxiliary
functions from the system $D_n\Psi=B\Psi$ yields
the four-point equation~\eqref{eq:diff4}.
Its coefficients depend only on $t_{n-1},t_n,t_{n+1}$
and the spectral parameter.
Their explicit expressions are given in
Appendix~\ref{app:S14}.

The terms containing $\lambda$ again combine into
the expression
\[
\lambda F_n(g_{n+1}v_{n+1}-g_nv_n),
\]
where now
\[
F_n=\frac{S_{n+1}(u_{n+2}-u_n)}{4S_n},\qquad
g_n=\frac{2P_{n-1,n}}{u_{n+1}-u_{n-1}} .
\]

Dividing by $F_n$, applying $(D_n-1)^{-1}$ and
dividing by $g_n$, as in Section~\ref{sec:S1},
we obtain the spectral equation
$\mathcal R_nv=\lambda v$, where
\begin{equation}\label{eq:S14Rn}
\begin{aligned}
\mathcal R_nv={}&
\frac{2S_{n-1}}{S_nP_{n-1,n}}\,v_{n+1}
+B_nv_n\\
&+\frac{2S_n}{S_{n-1}P_{n-1,n}}\,v_{n-1}\\
&+\frac{u_{n+1}-u_{n-1}}{2P_{n-1,n}}\,
(D_n-1)^{-1}\bigl(\Sigma_nv_n\bigr),
\end{aligned}
\end{equation}
with
\[
\begin{aligned}
B_n={}&
\frac{16\bigl(
4t_nt_{n-1}(t_n^2+2t_nt_{n-1}-t_{n-1}^2)
-b(t_n^2+t_{n-1}^2)\bigr)}
{r_nr_{n-1}p_{n,n-1}}\\
&+\frac{16\,t_{n-1}\rho_0}{r_{n-1}p_{n-1,n-2}},\\[4pt]
\Sigma_n={}&
\frac{32b\,t_n}{r_np_{n,n+1}}
-\frac{32b\,t_{n-1}}{r_{n-1}p_{n-1,n-2}}\\
&+\frac{128\,t_nt_{n-1}(t_n-t_{n-1})}{r_nr_{n-1}} .
\end{aligned}
\]

With a suitable choice of the summation constant,
we obtain
\[
\mathcal R_n(1)=0.
\]
For the symmetry $\rho_0$, we have
\[
(D_n-1)^{-1}(\Sigma_n\rho_0)=
\frac{64b\,t_{n-1}^2\,\bar p_{n,n-2}}
{r_{n-1}p_{n,n-1}p_{n-1,n-2}}.
\]
Consequently, up to a multiple of $\rho_0$,
\[
\begin{aligned}
\mathcal R_n(\rho_0)=\rho_1
={}&-\frac{32b}{p_{n,n-1}^2}
\Bigl(
\frac{t_n(t_{n-1}^2+t_nt_{n+1})}{p_{n,n+1}}\\
&\qquad\qquad
+\frac{t_{n-1}(t_n^2+t_{n-1}t_{n-2})}
{p_{n-1,n-2}}
\Bigr).
\end{aligned}
\]
Direct substitution into~\eqref{eq:lin} confirms
that $\rho_1$ is a higher-order $n$-symmetry
of~\eqref{eq:S14}.

\subsection{Construction of a $2\times2$ Lax pair}

For (S1), the construction of a $2\times2$ Lax pair
was based on the representation of the function $W$
as the square of a scalar eigenfunction.
For (S14), we use a different quadratic representation.

The change of variables $w_n=\sqrt{u_{n,x}}$ relates
the $x$-symmetry $\sigma_3$ to the mKdV equation.
The $x$-part of a classical Lax pair for the latter
equation is
\[
\psi_x=U\psi,\qquad
U=\left(\begin{array}{cc}
-\zeta&w_n\\
w_n&\zeta
\end{array}\right),\qquad
\psi=\left(\begin{array}{c}
\psi_1\\
\psi_2
\end{array}\right),
\]
where $\zeta$ is a spectral
parameter~\cite{AKNS74}.
Motivated by the relation between Lax representations
and B\"acklund transformations for the mKdV
equation~\cite{Wad74}, we seek a representation of
$v$ in terms of solutions of this system.

\subsubsection*{The $x$-part}

If $\psi_x=U\psi$, differentiation gives
\begin{equation}\label{eq:S14prod}
\begin{aligned}
(\psi_1^2)_x&=-2\zeta\psi_1^2+2w_n\psi_1\psi_2,\\
(\psi_1\psi_2)_x&=w_n(\psi_1^2+\psi_2^2),\\
(\psi_2^2)_x&=2\zeta\psi_2^2+2w_n\psi_1\psi_2 .
\end{aligned}
\end{equation}

Using~\eqref{eq:S14prod} repeatedly, we substitute
$v=\psi_1\psi_2$ into the third-order
equation~\eqref{eq:S14ode}.
The left-hand side reduces to
\[
(4\zeta^2-\mu)\,w_n(\psi_1^2+\psi_2^2).
\]
Thus, the representation $v=\psi_1\psi_2$ satisfies
the scalar equation identically when $\mu=4\zeta^2$,
that is,
\begin{equation}\label{eq:S14zeta}
b-\frac4\lambda=4\zeta^2,\qquad
\lambda=\frac4{b-4\zeta^2}.
\end{equation}
This determines the relation between the spectral
parameters of the two linear systems.

\subsubsection*{The $n$-part}

We now seek the discrete part of the Lax pair in
the form
\[
\psi_{n+1}=V_n\psi_n,
\]
where, apart from its dependence on the spectral
parameter, the $2\times2$ matrix $V_n$ depends only
on $u_{n+1}-u_n$, or equivalently on $t_n$.

The function $\psi_{n+1}$ must satisfy
$\psi_{n+1,x}=U_{n+1}\psi_{n+1}$, which gives
\[
D_xV_n=U_{n+1}V_n-V_nU_n,\qquad
D_xV_n=\frac{dV_n}{dt_n}\,t_n(S_n-2w_n).
\]
Both sides are linear in $w_n$.
Comparing the coefficients of $w_n$ and the remaining
terms, we obtain linear differential equations for
the four entries of $V_n$ as functions of $t_n$.
Their solution is unique up to a constant factor
and yields the matrix $V_n$ below.

We thus obtain the linear system
\[
\psi_{n,x}=U_n\psi_n,\qquad
\psi_{n+1}=V_n\psi_n
\]
with
\begin{equation}\label{eq:S14Lax}
U_n=\left(\begin{array}{cc}
-\zeta&w_n\\
w_n&\zeta
\end{array}\right),\qquad
V_n=\left(\begin{array}{cc}
\Delta_n-2\zeta&S_n\\
S_n&\Delta_n+2\zeta
\end{array}\right).
\end{equation}

Its compatibility condition is~\eqref{eq:S14}.
Indeed, the entries of
$D_xV_n+V_nU_n-U_{n+1}V_n$ give
\[
\begin{gathered}
D_x\Delta_n=S_n(w_{n+1}-w_n),\\
D_xS_n=\Delta_n(w_{n+1}-w_n),\\
w_{n+1}+w_n=S_n,
\end{gathered}
\]
where the last relation follows from the coefficient
of $\zeta$.
Since $S_n^2=\Delta_n^2-b$ and
$D_x\Delta_n=w_{n+1}^2-w_n^2$, these relations
are equivalent to~\eqref{eq:S14}.

With $\lambda$ given by~\eqref{eq:S14zeta}, every
solution
$\psi_n=(\psi_{n,1},\psi_{n,2})^{\mathsf T}$
of the $2\times2$ system gives a solution of
the $3\times3$ system~\eqref{eq:pair3} through
the relations
\[
\begin{aligned}
v={}&\Bigl(\frac\lambda4\Bigr)^n
\psi_{n,1}\psi_{n,2},\\
v_{[1]}={}&\Bigl(\frac\lambda4\Bigr)^n
\bigl(
w_n(\psi_{n,1}^2+\psi_{n,2}^2)
+b_{n-1}\psi_{n,1}\psi_{n,2}
\bigr),\\
v_{[-1]}={}&\Bigl(\frac\lambda4\Bigr)^n
\Bigl(
\frac\lambda4\,\psi_{n+1,1}\psi_{n+1,2}
+a_n\psi_{n,1}\psi_{n,2}
\Bigr).
\end{aligned}
\]

The factor $(\lambda/4)^n$ arises in the same way
as the factor $\lambda^n$ for (S1).
Since~\eqref{eq:S14ode} contains only $x$-derivatives,
the function $\kappa_n\psi_{n,1}\psi_{n,2}$ is also
a solution for any $\kappa_n$ depending only on $n$.
Substituting this expression into the $n$-part
of~\eqref{eq:pair3}, we obtain
\[
\kappa_{n+1}=\frac\lambda4\kappa_n,
\]
and hence $\kappa_n=(\lambda/4)^n$, up to an
overall constant factor.

Thus, the $3\times3$ Lax pair obtained from the
Laplace sequence is explicitly related to the
$2\times2$ representation~\eqref{eq:S14Lax}
through quadratic combinations of the components
of its solutions.
The relation between the corresponding spectral
parameters is given by~\eqref{eq:S14zeta}.

In contrast to (S1), where the construction uses
the square of a scalar eigenfunction, the present
representation involves the product of the two
components of a solution of the $2\times2$ system.

%=====================================================================
\section{Conclusion}\label{sec:discussion}
%=====================================================================

We have refined the Laplace-sequence approach
of~\cite{HKP16} to constructing Lax pairs for
semi-discrete hyperbolic equations. For the prescribed
ansatz, the leading terms of formal expansions at
$\lambda=0$ and $\lambda=\infty$ are specified using
known generalized symmetries. Matching powers of the
spectral parameter gives linear algebraic equations
for the unknown coefficient functions, which involve
neither derivatives nor shifts of those functions.
For equations (S1) and (S14) from 
classification~\cite{Gar23} we obtained explicit finite
reductions of Laplace sequence. One higher $x$-symmetry and one
$n$-symmetry, together with the classical symmetries,
suffice to determine the coefficients, with no prior
knowledge of recursion operators or of the full
symmetry hierarchies. For both equations we constructed $3\times3$ Lax pairs,
$2\times2$ Lax pairs related to them through quadratic combinations
of solutions, and recursion operators in both the $x$- and the
$n$-directions. To our knowledge, the recursion operators in the $n$-direction were not previously known.
The two reductions provide further
semi-discrete examples of the finite-reduction
mechanism studied in~\cite{HKP16,HFK24,FK24}, and
suggest that finite reductions may be recoverable from
finitely many symmetries in a wider class of
semi-discrete equations.
Extending the
procedure to reductions with more than three components
is a further direction, the classification of
equations with fifth-order $x$-symmetries~\cite{Gar25}
provides a natural class of examples.

\subsection*{Acknowledgements}

The author is grateful to I.~T.~Habibullin and
A.~R.~Khakimova for formulating the problem and
for valuable discussions.

%=====================================================================
\appendix
\section{Auxiliary expressions used in the computations}
%=====================================================================

\subsection{Equation (S1)}\label{app:S1}

We write $u=u_n$, $u_x=u_{n,x}$, etc., and use
the notation
\[
\Delta_n=u_{n+1}-u_n,\qquad
\Delta_{n-1}=u_n-u_{n-1},\qquad
E_{n-1}=R_{n-1}R_{n-2}+2u_{n-1}+2a.
\]

The functions $v_{[j]}$ are computed
using~\eqref{eq:chain}.
We list those entering~\eqref{eq:S1A}
and~\eqref{eq:S1B}.
Note that $v_{[2]}$ enters only $L^0$ and
$v_{[-2]}$ only $M^0$.

\paragraph{For $v=s_0=u_x$:}

\[
\begin{gathered}
v_{[1]}=
u_{xx}-\frac{R_{n-1}^2+2a+2u}{2R_{n-1}}\,u_x,
\qquad
v_{[-1]}=R_n\Delta_n,\\
v_{[-2]}=R_{n+1}(u_{n+2}-u_n),
\end{gathered}
\]
\[
\begin{aligned}
v_{[2]}={}&u_{xxx}\\
&+\frac{
2u_xu_{xx}
-2R_{n-1}^2(R_{n-1}+R_{n-2})u_{xx}
-(3R_{n-1}+R_{n-2})u_x^2
}{E_{n-1}}\\
&+\frac{
R_{n-1}^4+R_{n-1}^3R_{n-2}
-2R_{n-1}^2(a+u)+4(a+u)^2
}{E_{n-1}}\,u_x .
\end{aligned}
\]

\paragraph{For $v=s_1=u_{xxx}-3uu_x$:}

\[
\begin{aligned}
v_{[1]}={}&u_{xxxx}-3uu_{xx}-3u_x^2
+b_{n-1}(u_{xxx}-3uu_x),\\
v_{[-1]}={}&R_n\bigl(
(2a-u)\Delta_n-2R_nu_x-2u_{xx}
\bigr),\\
v_{[-2]}={}&R_{n+1}(R_n+R_{n+1})
\bigl(
-R_n^3-R_n^2R_{n+1}+3R_nu\\
&\qquad\qquad\qquad
+(4a+u)R_{n+1}+2u_x
\bigr).
\end{aligned}
\]

\paragraph{For $v=\rho_0=(R_n-R_{n-1})/(R_n+R_{n-1})$:}

\[
\begin{gathered}
v_{[1]}=-\frac{\Delta_{n-1}}{2R_{n-1}},\\
v_{[2]}=
\frac{(R_{n-1}+R_{n-2})
(R_{n-1}\Delta_{n-1}-u_x)}{E_{n-1}},\\
v_{[-1]}=
\frac{2R_n(R_{n+1}-R_{n-1})}
{(R_n+R_{n+1})(R_n+R_{n-1})}.
\end{gathered}
\]

\subsection{Equation (S14)}\label{app:S14}

We write $w=w_n$, $w_x=w_{n,x}$, etc., and use
the notation~\eqref{eq:S14t}, together with
\[
r_k=4t_k^2-b,\qquad
p_{ij}=4t_it_j+b,\qquad
\bar p_{ij}=4t_it_j-b.
\]
We also introduce the abbreviations
\[
\begin{gathered}
\varkappa_n=\Delta_nw+w_x,\qquad
\Phi_\pm=
\frac{b^2\pm16\,t_{n-1}^3t_{n-2}}
{t_{n-1}\,\bar p_{n-1,n-2}},\\
\frac{\Phi_-}2=
-\Delta_{n-1}
-\frac{S_{n-1}(\Delta_{n-1}+\Delta_{n-2})}
{S_{n-1}+S_{n-2}}.
\end{gathered}
\]

The functions $v_{[j]}$ entering~\eqref{eq:S14A}
and~\eqref{eq:S14B} are given below.

\paragraph{For $v=1$:}

\[
\begin{gathered}
v_{[1]}=b_{n-1}
=-\frac{2w\Delta_{n-1}}{S_{n-1}},\qquad
v_{[2]}=-4w^2+w\,\Phi_+,\\
v_{[-1]}=\frac{S_n}{w},\qquad
v_{[-2]}=
\frac{r_{n+1}\,p_{n,n+1}\,(t_n+t_{n+1})}
{16\,t_nt_{n+1}^2\,\varkappa_n}.
\end{gathered}
\]

\paragraph{For $v=u_{n,x}=w^2$:}

\[
\begin{gathered}
v_{[1]}=2ww_x+b_{n-1}w^2,\qquad
v_{[-1]}=S_nw_{n+1},\\
v_{[2]}=
2ww_{xx}-4w^4+w^3\Phi_++ww_x\Phi_-,\\
v_{[-2]}=
\frac{
r_{n+1}\,p_{n,n+1}
\bigl(
\bar p_{n,n+1}w
-2(t_n+t_{n+1})w^2
-2(t_n-t_{n+1})w_x
\bigr)}
{32\,t_nt_{n+1}^2\,\varkappa_n}.
\end{gathered}
\]

\paragraph{For $v=\sigma_3=2ww_{xx}-w_x^2-3w^4$:}

\[
\begin{gathered}
v_{[1]}=
2ww_{xxx}-12w^3w_x+b_{n-1}\sigma_3,\\
v_{[-1]}=
\Bigl(
bS_n-2bw+w^3-2S_nw^2
-2\Delta_nw_x-\frac{w_x^2}{w}
\Bigr)S_n .
\end{gathered}
\]

The expression for
$v_{[-2]}=D_nv_{[-1]}+a_{n,[-1]}v_{[-1]}$
is considerably longer and is omitted.
Neither $v_{[-1]}$ nor $v_{[-2]}$ contains $w_{xx}$.

\paragraph{For $v=\rho_0=-2b(t_n+t_{n-1})/p_{n,n-1}$:}

\[
\begin{gathered}
v_{[1]}=\frac{8b\,t_{n-1}w}{r_{n-1}},\qquad
v_{[2]}=
-\frac{2bw\,p_{n-1,n-2}}{\bar p_{n-1,n-2}},\\
v_{[-1]}=
-\frac{
b\,r_n\bigl(
(t_n+t_{n-1})p_{n,n+1}
-4t_nw\,(t_{n+1}-t_{n-1})
\bigr)}
{2t_nw\,p_{n,n+1}\,p_{n,n-1}} .
\end{gathered}
\]

\paragraph{The coefficients of~\eqref{eq:diff4}.}

Writing $\gamma_j=\gamma_j^0+\lambda\gamma_j^1$,
we obtain
\[
\begin{gathered}
\gamma_1^1=
-\frac{r_{n+1}\,p_{n,n+1}^2}
{16\,t_{n+1}^2r_n},\\
\gamma_0^1=
\frac{
r_{n+1}\,p_{n,n+1}\,p_{n,n-1}\,(t_n+t_{n+1})
}
{16\,t_{n+1}^2r_n\,(t_n+t_{n-1})},\\
\gamma_{-1}=
-\frac{
t_{n-1}^2\,r_{n+1}\,p_{n,n+1}\,(t_n+t_{n+1})
}
{
t_{n+1}^2\,r_{n-1}\,p_{n,n-1}\,(t_n+t_{n-1})
},\\
\gamma_1^0=
-\frac{p_{n,n+1}\,N_1}
{t_{n+1}^2r_n\,p_{n,n-1}(t_n+t_{n-1})},\\
\gamma_0^0=
\frac{r_{n+1}\,N_0}
{t_{n+1}^2r_nr_{n-1}(t_n+t_{n-1})},
\end{gathered}
\]
where, with $t_{\pm1}=t_{n\pm1}$ and $t_0=t_n$,
\[
\begin{aligned}
N_1={}&
b\,(t_0^2t_1+t_0^2t_{-1}-t_0t_1^2
+2t_0t_1t_{-1}-t_1^2t_{-1})\\
&+4t_0t_1t_{-1}\,
(t_0^2-2t_0t_1+t_0t_{-1}-t_1^2-t_1t_{-1}),\\
N_0={}&
b\,(t_0^2t_1+t_0^2t_{-1}
+2t_0t_1t_{-1}-t_0t_{-1}^2-t_1t_{-1}^2)\\
&+4t_0t_1t_{-1}\,
(t_0^2+t_0t_1-2t_0t_{-1}
-t_1t_{-1}-t_{-1}^2).
\end{aligned}
\]

%=====================================================================

\end{document}